# Calculation of eddy current time constants of a conductive cylindrical shell

Seung-Kyun Lee[1] and D. A. Seeber[2]

[1]GE HealthCare Technology & Innovation Center, Niskayuna, NY, USA
[2]GE HealthCare, Florence, SC, USA

**We present analytical calculation of eddy current decay time constants of a conductive cylindrical shell. In the limit of infinite length and small wall thickness, we derive a closed-form equation for the time constant as a function of the cylinder radius, surface conductivity, and the mode index (m, k) of the surface current. The results agree reasonably well with time constants determined experimentally or by numerical simulation in prior publications. Our results can inform engineering design and validate simulation in medical devices research where eddy current affects performance.**

***Index Terms*— Eddy current, MRI, time constant, analytical, gradient coil**

## I. Introduction

Eddy current induced in metallic objects by time-varying magnetic field is a significant problem in medical imaging devices that utilize switched magnetic fields. A prominent example is magnetic resonance imaging (MRI) scanners in which pulsed magnetic field gradients provide spatial encoding of nuclear spins. Magnetic particle imaging, transcranial magnetic stimulation, and field-cycled relaxometry devices are other examples where switched fields play an essential role. In MRI, gradient fields of tens to hundreds of mT/m switching at slew rates of hundreds of T/m/s are routinely used in modern scanners, causing substantial (>10% in magnetic field) eddy currents in nearby metallic components [1]. The eddy currents cause image artifacts such as distortion, blurring, and ghosting, and their hardware and software mitigation has been extensively studied [2]. Moreover, eddy current heating poses a challenge in the cryogenic design of MRI superconducting magnets [3]. Lorentz force acting on the eddy current also contributes to the acoustic noise and vibration of an MRI scanner [4].

Experimental measurement of the magnetic field produced by the eddy currents is generally straightforward, sensed by NMR field probes [5], inductive pickup coils [6], or solid-state magnetometers [7] providing sufficient accuracy and resolution to correct certain image distortions [8] in MRI. MR images themselves have been widely used to characterize and compensate eddy current fields [9]. However, given the layered and nested structure of a typical MRI scanner, it is often difficult to determine the source of the measured fields among different conductive components, and thereby inform engineering design on how to minimize the eddy current effect.

To address this, finite-element numerical simulations and circuit-model numerical analyses are often employed to elucidate the relationship between the eddy current and metallic composition of specific devices. For example, Rausch et al. [10] reported human MRI magnet design improvement by finite-element eddy current simulation including vibration. Sanchez et al. [11] calculated eddy current dynamics based on the mutual resistance and inductance between different current modes. These methods provide helpful computational workflow for quantitative analysis of eddy current fields in practical settings.

Comparatively few reports have been published on the analytical solution to the eddy current problem [12]. Unlike numerical methods that address specific situations, a closed-form analytical solution can provide first-principle guidance to the design of an imaging system in terms of dimensions, shapes, and material choice for its conducting components. Also, a readily available analytical formula, even for an idealized geometry, can provide a reference point in the vast design space to put specific numerical solutions into perspective and provide validation for simulation methodologies.

In this paper we seek an analytical solution for the transient eddy current in an infinitely long, thin-walled conductive cylindrical shell. In particular, we present a closed-form analytical equation for the decay time constants of the eigenmodes of the surface eddy current. The considered geometry, while simplified, is relevant for metallic cylinders in superconducting magnets, RF shields, and other conductive tubes used for passive shielding [4], shimming [3], and mechanical damping [13] in cylindrical MRI scanners. While our main analysis is for an infinitely long cylinder, we will show that the results are still useful in predicting time constants for finite-length cylinders.

## II. Theory

Below we lay out three methods of calculating the eddy current time constants ($\tau$) with different levels of sophistication and generalizability. These do not include finite-element numerical analysis (including boundary element method) that has been discussed in many publications [11], [14], [15]. We start with a heuristic argument for the order-of-magnitude estimate of the time constant, supported by dimensional analysis. This is followed by inductance matrix-based numerical analysis of the eddy current modes of a finite-length cylindrical shell where the current is limited to axi-symmetric flow. Finally we present a general solution for the time constant problem of an infinitely long cylindrical shell leading to a closed-form analytical expression of $\tau$ for arbitrary (axi-symmetric or not) current modes.

### *A. Order-of-magnitude estimation and dimensional analysis*

In a simple estimation, eddy current can be modeled as an inductor-resistor circuit, where the time constant $\tau$ of decay is given by the ratio between the inductance ($L$) and resistance ($R$): $\tau = L/R$. For a circular loop of a circular-cross section wire with conductivity $\sigma$, loop radius $r$, and wire radius $a$, they are $L \approx \mu_0 r \left(\ln(8r/a) - 1.75\right)$ [16] and $R = \sigma^{-1} \frac{2\pi r}{\pi a^2} = \sigma^{-1} 2r/a^2$. This leads to $\tau \approx \mu_0 \sigma a^2 \cdot C$ where $C$ is a dimensionless number on the order of unity whose exact value depends on the geometry. For an eddy current on a thin plate or shell, it is more appropriate to consider currents that are distributed on a two-dimensional surface. The width of such eddy current flowing in a loop on a thin plate can be crudely approximated as $w \approx r$, the average radius of the eddy current loop. Ignoring the skin effect by working in the low-frequency regime, the resistance of the eddy current “circuit” is then estimated as $R \approx \sigma^{-1} \frac{2\pi r}{rh} = 2\pi \sigma_s^{-1}$ where $h$ is the thickness of the conductor and we defined surface conductivity $\sigma_s \equiv \sigma h$ which has the unit of [S] = [$\Omega^{-1}$]. The inductance of a loop of current is a weak function of the cross section of the current flow, and can generally be written as $L = \mu_0 r \cdot C'$ where $C'$, as before, denotes a generic, geometry-dependent constant with no dimension. Combining the two equations for $L$ and $R$, we arrive at an expression for the decay time constant for a surface eddy current loop,

$$\tau = \frac{L}{R} \sim \mu_0 \sigma_s r \cdot \frac{C'}{2\pi} \propto \mu_0 \sigma_s r. \tag{1}$$

The scaling relationship between $\tau$ and the product $\mu_0 \sigma_s r$ can be derived more systematically through dimensional analysis [16]. Here we begin by writing the units (dimensions) of the relevant variables ($\tau$, $\mu_0$, $\sigma_s$, $r$) that are expected to enter into a surface eddy current equation in terms of the fundamental units, [m], [kg], [s], [A]:

$$\begin{gathered}
\tau: [\mathrm{s}] = [\mathrm{m}^0 \mathrm{kg}^0 \mathrm{s}^1 \mathrm{A}^0] \\
\mu_0: [\mathrm{H/m}] = [\mathrm{m}^1 \mathrm{kg}^1 \mathrm{s}^{-2} \mathrm{A}^{-2}] \\
\sigma_s: [\Omega^{-1}] = [\mathrm{m}^{-2} \mathrm{kg}^{-1} \mathrm{s}^3 \mathrm{A}^2] \\
r: [\mathrm{m}] = [\mathrm{m}^1 \mathrm{kg}^0 \mathrm{s}^0 \mathrm{A}^0]
\end{gathered} \tag{2}$$

If these are related by a multiplicative relationship of the form

$$\tau^{e_1} \mu_0^{e_2} \sigma_s^{e_3} r^{e_4} = const. \, (\text{dimensionless}), \tag{3}$$

the exponents $e_1, \cdots, e_4$ must satisfy a set of linear equations in order to ensure matched dimensions on both sides of Eq. (3). The equations can be written in the matrix form

$$\begin{pmatrix} 0 & 1 & -2 & 1 \\ 0 & 1 & -1 & 0 \\ 1 & -2 & 3 & 0 \\ 0 & -2 & 2 & 0 \end{pmatrix} \begin{pmatrix} e_1 \\ e_2 \\ e_3 \\ e_4 \end{pmatrix} = \begin{pmatrix} 0 \\ 0 \\ 0 \\ 0 \end{pmatrix} \tag{4}$$

where each (n-th) column of the $4 \times 4$ matrix corresponds to the exponents of the four fundamental units m, kg, s, A of the n-th variable of Eq. (2). The first row of Eq. (4), for example, states that the total count (power) of the unit of length [m] on the left-hand side of Eq. (3) is zero because the right-hand side has no length dimension.

Eq. (4) has a unique solution normalized to $e_1 = 1$,

$$\begin{pmatrix} e_1 \\ e_2 \\ e_3 \\ e_4 \end{pmatrix} = \begin{pmatrix} 1 \\ -1 \\ -1 \\ -1 \end{pmatrix} \tag{5}$$

which corresponds to, from Eq. (3),

$$\tau = \mu_0 \sigma_s r \cdot const. \tag{6}$$

This is the scaling relationship between an eddy current time constant and surface conductivity of a thin conductive shell with a characteristic length scale of $r$. For an infinitely long cylindrical shell, $r$ is naturally taken as the radius of the axial cross section of the shell. We will see in Section C that the dimensionless constant in Eq. (6) depends on the mode shape of the eddy current, and equals 1/2 for the longest time constant of axi-symmetric ($m = 0$) current modes.

### *B. Axi-symmetric eddy current modes of a finite-length cylindrical shell*

In the first half of this section, $n$ and $m$ are used to label discrete current rings and their current, resistance, and inductance. Later, $n$ (axial) and $m$ (azimuthal) will label current eigenmodes and their time constants. The distinction should be clear from the context and the variables used. To further avoid confusion, however, we will also introduce an index $n_z$ to be specifically used for axial mode numbers.

The surface current eigenmodes and corresponding time constants of a finite-length cylindrical shell can be calculated relatively easily for axi-symmetric currents by a numerical method. If the current in the cylinder is known to be axi-symmetric, that is, flows only in the azimuthal direction with its amplitude depending only on z (axial coordinate), then the cylinder can be divided into N narrow rings that are inductively coupled (Fig. 1). Here we ignore differential current flow at different depths in the shell by working in the thin-shell (low frequency) limit. If the width (z-extent) of individual rings is much smaller than the characteristic length scale of the problem (typically on the order of the cylinder radius), the surface current distribution on the shell can be well represented by the N discrete currents ($I_n, n = 1, \cdots, N$) in the rings. The current eigenmodes are vectors in the linear space defined by such currents. This can be found by requiring that for each ring, the Kirchhoff’s voltage law is satisfied : $d\Phi_n/dt + I_n R_n = 0$ . Here $R_n$ is the ring’s electrical resistance, and the flux $\Phi_n$ is contributed by all currents through the mutual inductance matrix $M_{nm}$:

$$\Phi_n = \sum_{m=1}^{N} M_{nm} I_m, \;\; n = 1, 2, \cdots, N. \tag{7}$$

In the matrix notation, the time evolution of the ring currents, after the external driving field is turned off, is determined by

$$\mathbf{M} \frac{d\mathbf{I}}{dt} + \mathbf{R}\mathbf{I} = \mathbf{0} \tag{8}$$

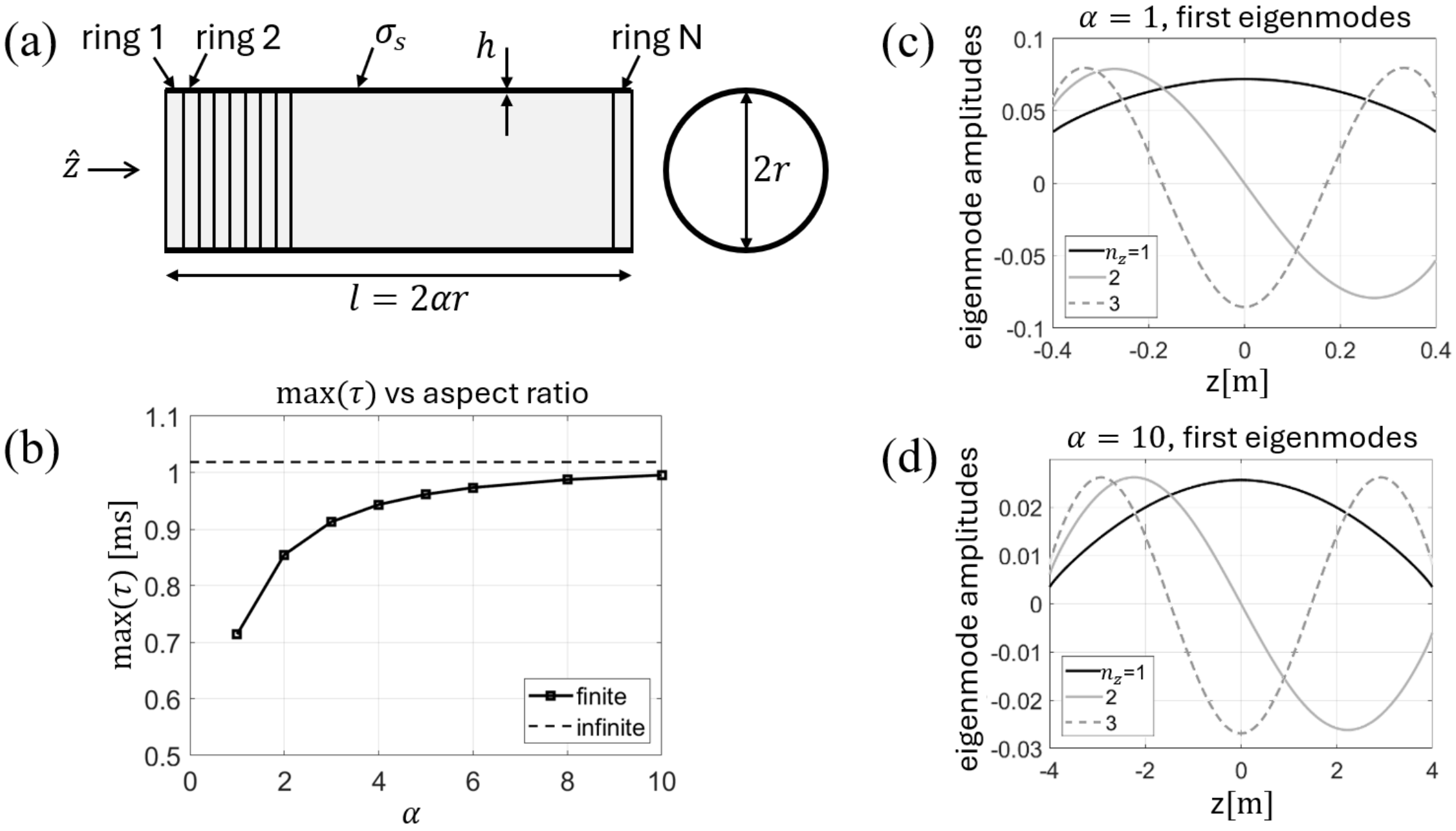

**Figure 1**. (a) A finite-length cylindrical shell divided into $N$ rings for axi-symmetric current eigenmode calculation. The surface conductivity $\sigma_s$ equals the bulk conductivity ($\sigma$) times the thickness $h$ of the wall. (b) Maximum time constant as a function of the aspect ratio $\alpha$ of the cylinder, in comparison with the analytical solution (dashed line) for an infinite $\alpha$. (c, d) First three current eigenmodes for $\alpha = 1$ and 10, respectively. Note that stream function eigenmodes (such as in ref [11]) correspond to the integral of the current eigenmodes.

where $\mathbf{R}$ is the diagonal matrix of $R_n$, $n = 1, 2, \cdots, N$. Eq. (8) can be written as

$$\frac{d\mathbf{I}}{dt} = -\mathbf{A}\mathbf{I} \tag{9}$$

where

$$\mathbf{A} \equiv \mathbf{M}^{-1}\mathbf{R}. \tag{10}$$

Equation (9) indicates that for a current eigenvector $\mathbf{I}_n$ satisfying

$$\mathbf{A}\mathbf{I}_n = a_n\mathbf{I}_n \tag{11}$$

the temporal evolution is a single-exponential decay with a time constant of $\tau_n \equiv 1/a_n$,

$$\mathbf{I}_n(t) = \mathbf{I}_n(0)\exp(-t/\tau_n). \tag{12}$$

Therefore the time constants of axi-symmetric current modes in the shell can be found from the eigenvalues of matrix $\mathbf{A}$. In the following we will use $n_z = 1, 2, \cdots, N$ to denote eigenmode indices, to distinguish it from the ring number $n$ used in Eq. (7).

Numerically, the matrix $\mathbf{M}$ can be quickly calculated from the closed-form analytical formula for the mutual inductance between concentric rings [16]. Its diagonal elements correspond to the self-inductance of individual rings, that can be computed from a number of published expressions [17]. The matrix $\mathbf{R}$ is diagonal with identical diagonal elements corresponding to the resistance of one ring with cross section $dz \times h$, where $dz$ is the width of individual rings. The resulting, square symmetric matrix $\mathbf{A}$ can be solved for its eigenspace using readily available algorithms such as the “eig” function in Matlab (MathWorks, Natick, MA, USA). The smallest eigenvalue then determines the longest time constant $\tau_{max}$ of the finite cylindrical shell under consideration.

As an example, we have computed the axi-symmetric current eigenmodes and eigenvalues of a 40 cm-radius cylindrical shell (thickness $h$ = 3 mm) of different lengths, ranging from 2 to 20 times the radius (80 cm to 800 cm, or length-to-diameter aspect ratio $\alpha$ = 1 to 10). See Fig. 1(a). The other parameters were: width of individual rings $dz$ = 3 mm and conductivity (316 stainless steel) $\sigma = 1.35 \times 10^6$ S/m. We note that the results were not sensitive to the exact axial discretization interval $dz$.

Figure 1(b-d) summarize the results of numerical calculation. The maximum time constant monotonically increased with the aspect ratio $\alpha$ (Fig. 1b), and approached the value for an infinite-length cylinder $\mu_0\sigma_s r/2 = 1.019$ [ms], which will be discussed in Section C. The first three ($n_z = 1, 2, 3$) current eigenmodes resembled sine waves with half wavelengths approximately equal to $l/n_z$. Sine wave resemblance was stronger for the cylinder with $\alpha = 10$, suggesting that for a long cylinder, Fourier basis functions $\{e^{ikz}, k = \pi n_z/l\}$ may be a good approximation for the axial eigenmodes. Numerically calculated time constants for the first 20 ($\alpha$ = 1) and 200 ($\alpha$ = 10) modes are plotted in Fig. 2.

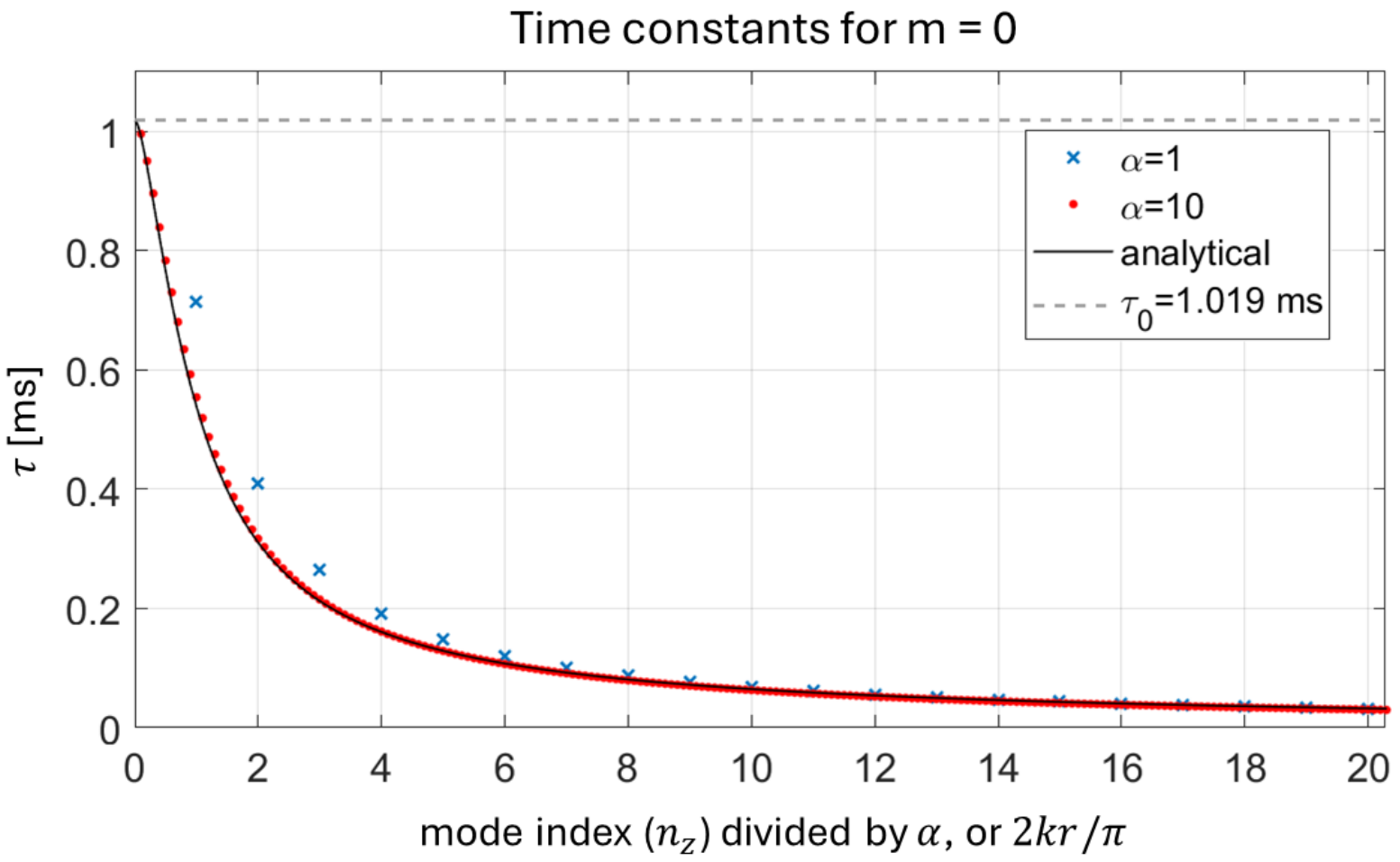

**Figure 2.** Axi-symmetric (m = 0) eddy current time constants as a function of the eigenmode index ($n_z$) divided by the aspect ratio ($\alpha$) for short ($\alpha$ = 1) and long ($\alpha$ = 10) cylinders with radius = 40 cm, thickness = 3 mm made of 316 stainless steel. The quantity $n_z/\alpha = 2rn_z/l$ is approximately equal to the number of half-waves in the cylinder diameter, and corresponds to $2kr/\pi$ where $k$ is the angular wavenumber. Solid black line indicates the analytical solution for an infinitely long cylindrical shell as a function of $2kr/\pi$, with the maximum value $\tau_0$ = 1.019 ms.

## *C. Analytical solution for the time constants of an infinitely long cylindrical shell*

### 1) *Surface Eddy Current Equation:*

We formulate the surface eddy current problem in terms of the stream function $T$ and its magnetostatic field $B_\perp$ on the surface of the cylinder. Here $B_\perp$ is the component of the magnetic field perpendicular to the surface. The stream function is a representation of distributed surface current which has zero divergence, and has been used by many authors for surface coil design (such as for MRI gradient coils)[18]. Formally it can be defined as

$$\vec{j}(\vec{r}) = \nabla \times \left(T(\vec{r})\hat{n}(\vec{r})\right) \tag{13}$$

where $\hat{n}$ is the unit normal vector on the surface at the location where $T$ is defined. The stream function has the unit of [A], and can be alternatively viewed as the surface density of magnetic dipole moments (which also has the units of [$Am^2/m^2$] = [A]) that are equivalent to the surface current distribution $\vec{j}(\vec{r})$[19].

We assume that at $t = 0$, the shell had an initial surface current defined by $T(t = 0) = T_0(\phi, z)$. In MRI, such current could have been established as an eddy current in a metallic cylinder of the main magnet surrounding a gradient coil that applies a pulsed magnetic field. We assume that at $t > 0$, there is no change of external magnetic fields (e.g., the gradient coil pulsing has stopped), and investigate how the stream function $T = T_0$ evolves in time, under the effect of its own magnetic field. Qualitatively, $T_0$ is expected to start its decay due to the surface resistance of the shell. As this happens the self-generated magnetic field changes in time which then incurs inductive electromotive force to influence the decay. The interplay between dissipation and induction will govern the spatio-temporal evolution of the stream function, until the current decays to zero everywhere on the cylinder.

In the low-frequency regime where displacement current can be ignored, the relationship between the surface current stream function and the instantaneous surface-normal magnetic field satisfy the following simple equation:

$$\frac{\partial B_\perp}{\partial t} = \sigma_s^{-1}\nabla^2 T. \tag{14}$$

While this can be derived from the Maxwell’s equations [20], below we provide a more intuitive rationale for Eq. (14). Let us consider an eddy current surface divided into a rectangular grid (Fig. 3). At each grid point a stream function $T$ and the normal magnetic field $B_\perp$ are defined. Now let us consider an oriented rectangular loop $a \rightarrow b \rightarrow c \rightarrow d$ and analyze the inductive and resistive voltages. Assuming that the grid size is much smaller than the eddy current length scales, the inductive voltage drop (negative of the electromotive force) along the loop *abcd* is given by

$$V_{ind} = \frac{\partial B_\perp}{\partial t} \cdot A_{loop} \tag{15}$$

where $A_{loop}$ is the area of the loop. On the other hand, the surface current flowing in the loop produces a resistive voltage drop given by

$$\begin{gathered}
R_{ab}I_{ab} + R_{bc}I_{bc} + R_{cd}I_{cd} + R_{da}I_{da} = \\
\sigma_s^{-1}\frac{l_{ab}}{w_{ab}}\, j_{ab}w_{ab} + (\text{same for the other 3 terms}) = \\
\sigma_s^{-1}(l_{ab}j_{ab} + l_{bc}j_{bc} + l_{cd}j_{cd} + l_{da}j_{da}) = \\
\sigma_s^{-1}(\nabla \times \vec{j}) \cdot \hat{n}A_{loop}.
\end{gathered} \tag{16}$$

Here $R_{ab}$, $I_{ab}$, $l_{ab}$ and $w_{ab}$ are the resistance, current, length and width of the current path segment $ab$ in Fig. 3. In the last equality we used the line-integral definition of a curl operator in a small loop. The right-hand side of Eq. (16) can be expressed in terms of $T$ through Eq. (13) and reduced by vector operator identity as

$$\sigma_s^{-1}(\nabla \times \vec{j}) \cdot \hat{n}A_{loop} = \sigma_s^{-1}\nabla \times \nabla \times (T\hat{n}) \cdot \hat{n}A_{loop}$$
$$= -\sigma_s^{-1}\nabla^2 T \cdot A_{loop}. \tag{17}$$

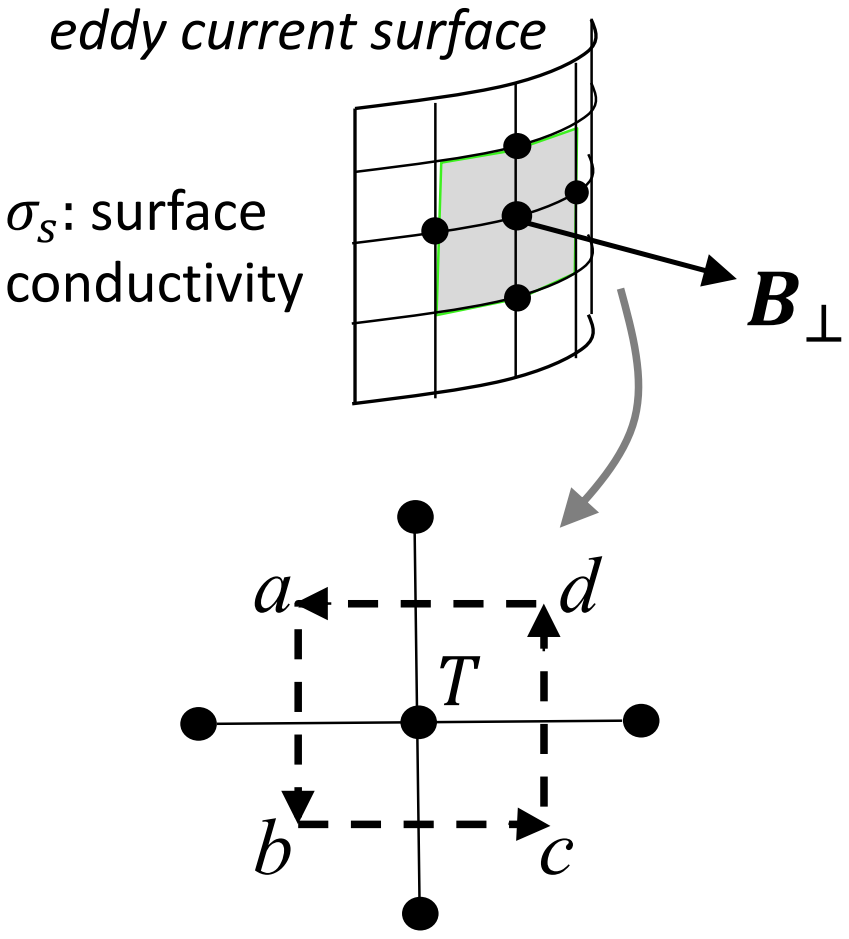

**Figure 3.** Eddy current surface where the stream function and the normal magnetic field are defined on a square grid. This picture is used to explain the surface eddy current equation Eq. (14).

This leads to the expression for the resistive voltage drop

$$V_{resis} = -\sigma_s^{-1}\nabla^2 T \cdot A_{loop}. \tag{18}$$

By requiring the total voltage drop $V_{ind} + V_{resis}$ to be zero from the Kirchhoff's voltage law, we obtain Eq. (14).

2) *Harmonic Modes of T as Eigenmodes*:

The self-generated surface-normal magnetic field can be obtained from the stream function through magnetostatic calculation which is a linear operation. Their relationship, therefore, can be expressed as

$$B_\perp = \mathcal{L}T \tag{19}$$

where $\mathcal{L}$ is a linear operator.

In an infinitely long cylinder, solution of Eq. (14) is greatly simplified through the realization that the harmonic modes of $T$ are eigenfunctions of both $\mathcal{L}$ and $\nabla^2$. A harmonic mode of a cylindrical stream function can be defined as

$$T_{km}(\phi, z) \equiv \frac{1}{2\pi} e^{ikz+im\phi} \tag{20}$$

where the mode indices $k$, $m$ satisfy $-\infty < k < \infty$ and $m = 0, 1, 2, \cdots$. The function $T_{km}$ is dimensionless (as opposed to $T$, measured in [A]) and satisfy the orthonormality condition,

$$\int_{-\infty}^{\infty}\int_0^{2\pi} T_{km}T^*_{k'm'}\, d\phi dz = \delta_{mm'}\delta(k - k'). \tag{21}$$

Its Laplacian in the cylindrical coordinates, having no radial dependence, is

$$\nabla^2 T_{km}(\phi, z) = \left(\frac{1}{r^2}\frac{\partial^2}{\partial \phi^2} + \frac{\partial^2}{\partial z^2}\right) T_{km}$$
$$= -\left(\frac{m^2}{r^2} + k^2\right) T_{km} \equiv -\lambda_{km}T_{km} \tag{22}$$

where we have defined $\lambda_{km} = m^2/r^2 + k^2$ as the negative eigenvalue of $\nabla^2$.

The magnetic field operator $\mathcal{L}$ can be obtained from the cylindrical-coordinate expansion of the magnetostatic Green's function $1/|\vec{r} - \vec{r}'|$. The process is detailed in ref. [21]; here we provide a brief summary and the main result.

In this paragraph, the prime ($'$) indicates the source position in magnetostatics. As in the electrostatics, the magnetostatic Green's function defines the functional dependence of the scalar potential at $\vec{r}$ on the magnetic (mono)pole at $\vec{r}'$. The magnetic scalar potential of distributed magnetic poles is obtained by projecting (i.e., taking the overlap integral of) the Green's function onto the pole's distribution function. Mathematically, the Green's function can be expressed as a weighted sum of the products of a function of $\vec{r}$ only, and a function of $\vec{r}'$ only. In the cylindrical coordinates, those functions consist of $T_{km}(\phi, z)$ (or $T_{km}(\phi', z')$) of Eq. (20) times a radial function. Because of the orthonormality Eq. (21), projecting the Green's function expressed in this way onto a source pole distribution of form $T_{km}(\phi', z')$ will cause all but one term in the expansion to vanish, leaving only a single, $T_{km}(\phi, z)$ -dependent term as the resulting scalar potential. This convenient preservation of the $\phi, z$ dependence of a cylindrical harmonic mode in the pole-to-potential conversion is also applicable when magnetic monopole distribution is replaced by magnetic dipole distribution (=stream function) and the scalar potential is replaced by radial magnetic field ($B_\perp$). This is because the corresponding transfer (Green's) function is obtained by radial partial derivatives of the original Green's function, $G_{new} = -\frac{\partial}{\partial r}\frac{\partial}{\partial r'}G_{orig}(\vec{r}, \vec{r}')$. Such operation does not affect the $\phi, z$ (or $\phi', z'$) dependence of any of the Green's function expansion terms, therefore still preserving the cylindrical harmonic mode when going from $T$ to $B_\perp$.

It follows that the normal (radial) magnetic field produced by a surface dipole density with shape $T_{km}(\phi, z)$ has the same shape in the $\phi z$ plane for any given $(k, m)$; in other words, $T_{km}(\phi, z)$ is an eigenfunction of $\mathcal{L}$ . If we define the corresponding eigenvalue as $\beta_{km}$, we have

$$B_\perp(\phi, z) = \beta_{km}T_{km}(\phi, z). \tag{23}$$

The eigenvalue is calculated to be (see ref. [21])

$$\beta_{km} = -\mu_0 r k^2 I'_m(|kr|)K'_m(|kr|). \tag{24}$$

where $I_m$ and $K_m$ are the modified Bessel functions and the prime ($'$) denotes the total derivative with respect to the argument. Because $I_m$ monotonically increases and $K_m$ decreases, $\beta_{km} > 0$. The appearance of the product $I'_m K'_m$ is also seen in magnetic energy expression on a cylindrical surface [22].

3) *Time Constant Formula:*

Now assume that a stream function mode $T_{km}(\phi, z)$ decays with a temporally changing amplitude $a(t)$, $T = a(t)T_{km}$. Combining Eqs. (14), (22), (23), we obtain an equation for $a(t)$,

$$\beta_{km}\frac{da}{dt}T_{km} = -\sigma_s^{-1}\lambda_{km}a(t)T_{km}$$
$$\frac{da}{dt} = -\sigma_s^{-1}\beta_{km}^{-1}\lambda_{km}a(t) \tag{25}$$

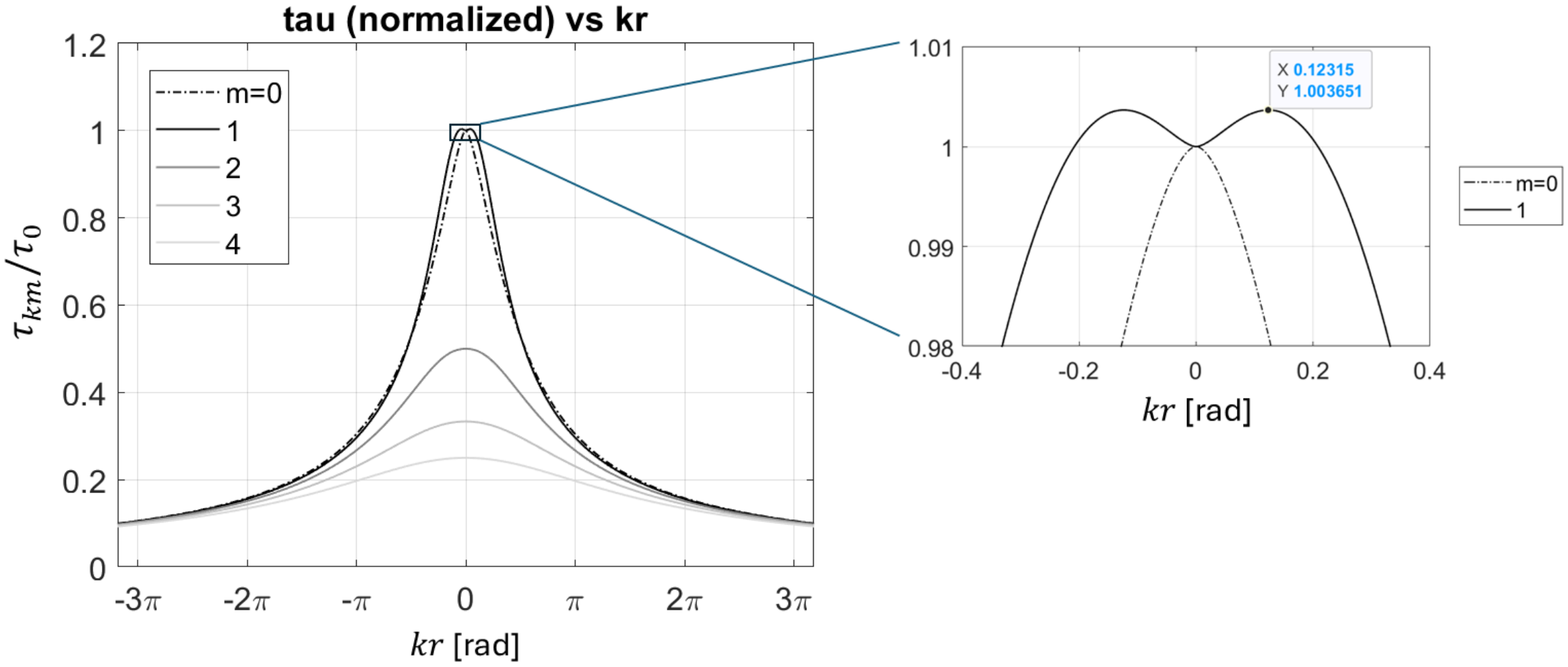

**Figure 4.** Normalized eddy current time constants of an infinitely long cylindrical shell as a function of $kr$ from the analytical formula. The time constants are normalized to that of $m = 0, k = 0$. Plots are shown for the azimuthal surface current modes $m$ = 0 to 4. The figure on the right shows the close-up view of $\tau_{km}/\tau_0$ for $m$ = 0 and 1. The data marker indicates the maximum $\tau$ for $m = 1$.

from which we have

$$a(t) = a(0)e^{-t/\tau_{km}} \tag{26}$$

where

$$\tau_{km} = \frac{\sigma_s \beta_{km}}{\lambda_{km}}. \tag{27}$$

From Eqs. (22), (24), we arrive at the desired expression for the time constant,

$$\tau_{km} = -\mu_0 \sigma_s r \frac{k^2 r^2 \, I'_m(|kr|) K'_m(|kr|)}{m^2 + k^2 r^2}. \tag{28}$$

This is our main result. Using the Bessel function identities $I'_m = (I_{m-1} + I_{m+1})/2$ and $K'_m = -(K_{m-1} + K_{m+1})/2$, Eq. (28) can be also written as

$$\tau_{km} = \mu_0 \sigma_s r \frac{k^2 r^2}{4(m^2 + k^2 r^2)} \cdot$$

$$\left(I_{m-1}(|kr|) + I_{m+1}(|kr|)\right)\left(K_{m-1}(|kr|) + K_{m+1}(|kr|)\right). \tag{29}$$

Eq. (29) may be easier to implement numerically.

As a special case, when $m = 0$, Eq. (29) becomes

$$\tau_{k0} = \mu_0 \sigma_s r \cdot I_1(|kr|) K_1(|kr|). \tag{30}$$

As a function of $k$, the time constant $\tau_{k0}$ is the greatest when $k = 0$, where

$$\tau_{00} = \frac{\mu_0 \sigma_s r}{2}. \tag{31}$$

At non-zero $m = 1, 2, \cdots$, it can be shown from the limiting behaviors of the modified Bessel functions that the time constant at the long wavelength limit $k \to 0$ is given by

$$\tau_{0m} = \frac{\mu_0 \sigma_s r}{2m}, \qquad m \geq 1. \tag{32}$$

Therefore $m = 0$ and 1 share the same long-wavelength limit value for the time constant, $\tau_{00} = \tau_{01}$. For simplicity we will call this value as $\tau_0 \equiv \mu_0 \sigma_s r/2$.

At all $m$ other than $m = 1$, Eqs. (31, 32) (which correspond to $k = 0$) give the maximum $\tau$ over all $k$ values. For $m = 1$, the maximum of $\tau_{k1}$ occurs at $|kr| \approx 0.1237$ at which point the time constant is $\max\limits_{k} \tau_{k1} \approx 1.00365 \, \tau_0$. The ~0.4% difference between the true maximum and $\tau_0$ may be ignored in most practical situations. In this sense, Eqs. (31,32) can be taken as the equations for the maximum time constant of eddy current in an infinitely long cylindrical shell for a given azimuthal mode $m$.

### 4) *Time Constant Plots:*

Figure 2 compares $\tau_{k0}$ as a function of $2kr/\pi$ with numerically calculated, axi-symmetric ($m = 0$) mode time constants for two finite-length cylinders (Section B). As the cylinder’s aspect ratio increases, the finite-length cylinder results converge to the analytical solution (solid black line).

Figure 4 plots the ratio $\tau_{km}/\tau_0$ as a function of $kr$ at different $m$ values. The time constant is generally a decreasing function of both |k| and m, which indicates faster eddy current decay for modes with higher spatial frequencies. One exception to this, namely the maximization of $\tau_{k1}$ at a non-zero $|k|$, is highlighted in the zoomed plot in Fig. 4.

The time constants for realistic cylinder radius and conductivity values are shown in Fig. 5. We consider three examples for the radius, thickness and conductivity: (i) aluminum thermal shield of a superconducting magnet (r = 46.5 cm, $\sigma$ = $3.23 \times 10^7$ S/m, thickness = 3 mm), (ii) stainless steel warm bore of the magnet (r = 45 cm, $\sigma$ = $1.35 \times 10^6$ S/m, thickness = 5 mm), and (iii) phosphor bronze mesh RF shield (r = 32.5 cm, $\sigma$ = $1.04 \times 10^7$ S/m, effective thickness = 0.013 mm). For the RF shield, the effective thickness was calculated to match the total conductor area of the cross section of the mesh used in ref. [23]. The lowest mode ($m = k = 0$) time constants of the three cylinders are $\tau_0$ = 28.3 ms, 1.91 ms, and 27.6 $\mu$s, respectively. Figure 5 shows that the eddy current decay is about an order of magnitude faster at $k \approx 20$ rad/m for these cylinders. The large difference among the three cylinders mostly stem from the surface conductivity ($\sigma \times$ thickness) difference. Although Fig. 5 is for infinitely long cylinders, as shown in the next Section the results are still representative of cylinders of realistic lengths, and can guide engineering and experimental designs. For example, the short-lived ($\tau < 28\ \mu s$) eddy current from the thin RF shield is not likely to be detected in most image-based eddy current measurements [9].

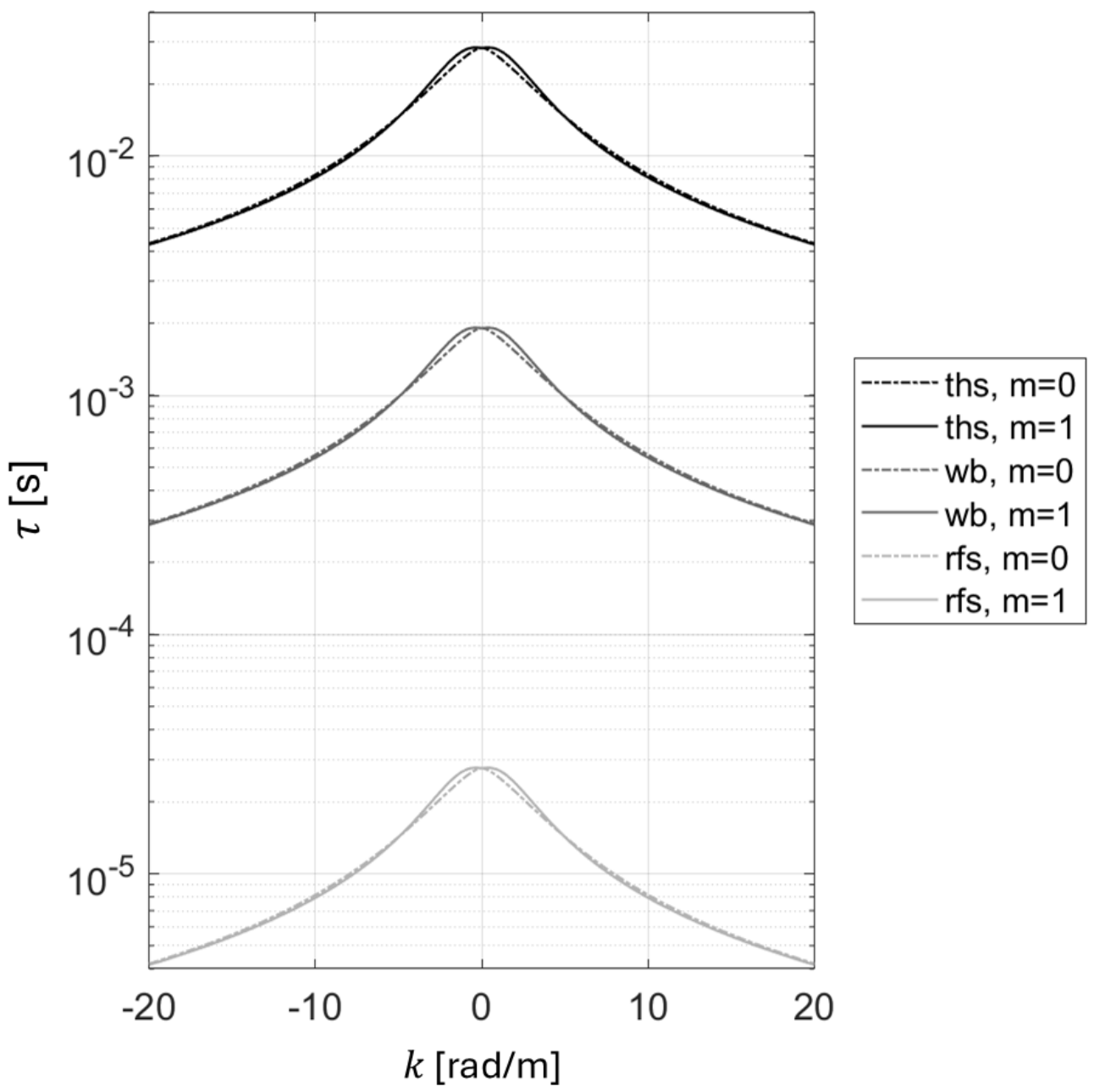

**Figure 5.** Time constants for metallic cylinders with representative radial dimensions and conductivity: thermal shield (ths), warm bore (wb), and radio-frequency shield (rfs).

## III. COMPARISON WITH OTHER PUBLISHED RESULTS

Uniform, axi-symmetric eddy current time constant for an infinitely long cylindrical shell has been calculated previously [24] based on electromagnetic induction by a spatially uniform, axial magnetic field that was applied in a step-function manner. The result, $\tau = \mu_0 \sigma r \Delta / 2$, where $\Delta$ denoted the thickness of the shell, is the same as Eq. (31).

Our derivation in Section IIC was for an infinitely long cylinder, but the results can still provide useful estimates for eddy current decay times in finite-length cylinders. One such example is shown below.

Sanchez et al [11], [25] have studied the eigenmodes of eddy current decay in a finite-length conductive cylindrical shell using boundary element numerical analysis and bench experiment. Their model was a metallic cylindrical shell (conductivity = $3.226 \times 10^7$ S/m, consistent with aluminum alloy) with length = 0.387 m, mean radius = 0.176 m (aspect ratio $\alpha$ = 1.098), and thickness = 3 mm.

Figure 6 compares the time constants obtained from the analytical formula Eq. (29) with experimental and simulated values from Ref [11]. In applying Eq. (29), we assumed that the $n_z$-th axial mode in the finite cylinder corresponds to an axial wave whose half wavelength $\pi/k$ is $l/n_z$ (that is, $n_z$ is the number of lobes in the cylinder length). Despite the

(a)

| Mode | | | | | $\tau$ [ms] | | | Note |
|---|---|---|---|---|---|---|---|---|
| $m$ | $n_z$ | $\lambda_L$ [m] | $k$ [rad/m] | $kr$ [rad] | experi | simul | analytic | |
| 0 | 1 | 0.774 | 8.118 | 1.429 | | 6.40 | 5.008 | Uniform B0 |
| 0 | 2 | 0.387 | 16.236 | 2.857 | 3.78 | 3.80 | 2.956 | Z gradient |
| 2 | 1 | 0.774 | 8.118 | 1.429 | | 3.49 | 3.665 | High order shim |
| 1 | 2 | 0.387 | 16.236 | 2.857 | | 2.64 | 2.873 | Transverse gradient |

(b)

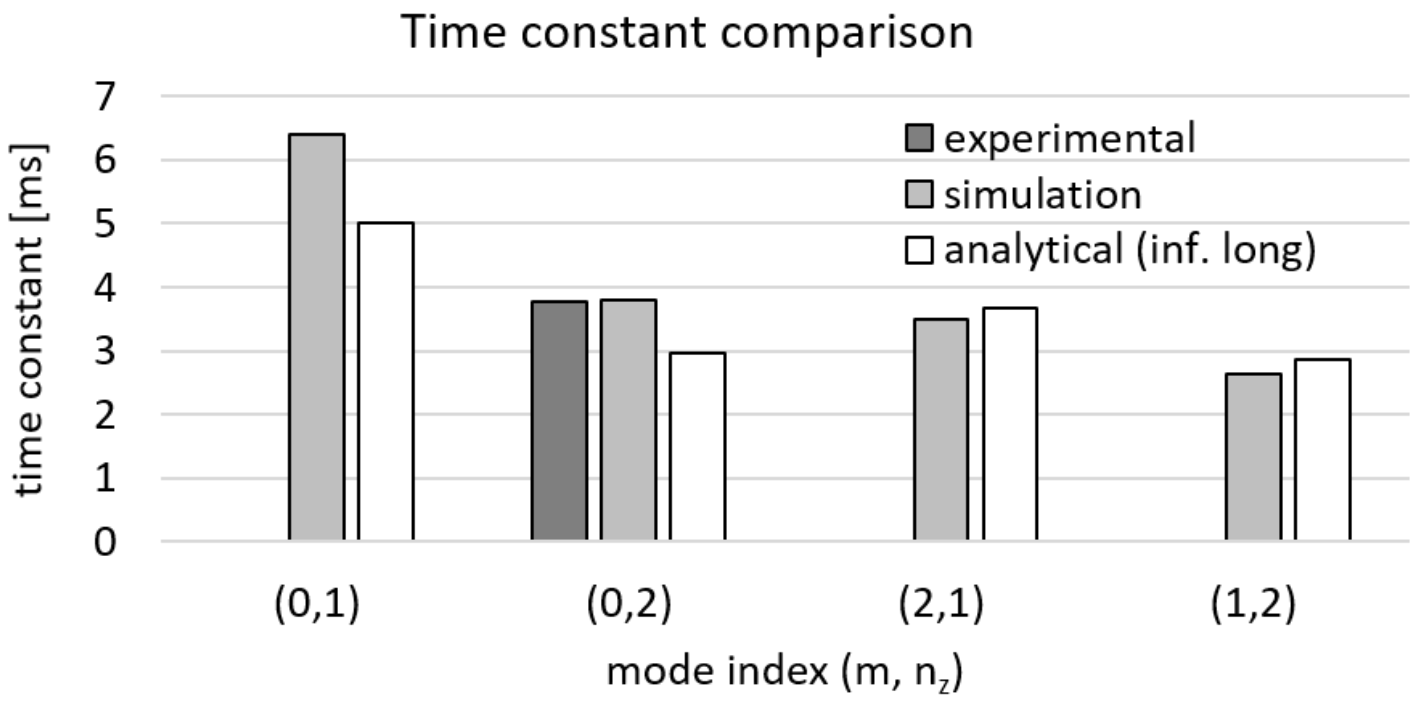

**Figure 6.** Table (a) and bar graphs (b) of eddy current time constants reported in Ref [11], compared with the analytical calculation for an infinite cylinder. The mode index $n_z$ corresponds to the number of half periods (lobes) in the stream function along the length of the cylinder. The other symbols are: $m$, azimuthal mode index; $\lambda_L$, axial wavelength; $k = 2\pi/\lambda_L$; $r$, radius of cylinder.

relatively small aspect ratio considered in Ref [11], our analytical solution agreed reasonably well (within 25%) with simulation. The agreement is stronger for the two highest-order eigenmodes (1,2) and (2,1), which can be understood based on the fact that the decay of more localized (with higher spatial frequency) surface currents is less affected by the cylinder boundaries. For the two axi-symmetric modes ($m = 0$), our method underestimated $\tau$ compared to simulation. This may be explained from the observation that for a finite-length cylinder with a small aspect ratio, the current eigenmodes with $n_z = 1$ and 2 have a half-wavelength significantly longer than $l/n_z$ (Fig. 1c); the ends of the cylinder fall short of being a node. By ignoring this and equating $l/n_z$ with the half wavelength, we effectively overestimated the wavevector $k$ and therefore underestimated $\tau$.

It is to be noted that unlike in Ref. [11], [25], our treatment of the eddy current ignored current distribution in the thickness direction of the shell. This is acceptable in practice as long as the time scale of surface current decay is substantially longer than the current diffusion time across the thickness. This is valid when the skin depth $\delta_{skin}$ at the characteristic frequency of surface current change is much larger than the cylinder’s wall thickness $h$. In Fig. 6, we find that the shortest $\tau$ (2.64 ms) and its inverse ($\omega = 1/\tau \approx 2\pi \times 60.3$ Hz) correspond to a skin depth of 11.4 mm. This is about 3.8 times larger than the wall thickness, which is consistent with the thin wall approximation.

## IV. Discussion

Our results clearly demonstrate that eddy current decay of a cylindrical shell is not single exponential, or even reduced to a few discrete exponential decays, but rather characterized by a continuum of time constants. This explains why many measured eddy current decay curves [26] tend to exhibit a slowly decaying tail. The time constant spectrum has an upper bound determined by the cylinder’s radius and surface conductivity. This observation can be used to rule out certain device components as the source of long-lasting eddy currents. In Fig. 5, for example, none of the cylinders would support eddy current decay with time constants greater than 30 ms; measurement of longer-lasting decays would indicate contributions from larger or more conductive components in the system, such as superconducting shim coils. Alternatively, the slow electromagnetic disturbance may originate from mechanisms other than eddy current, such as thermal drift or driver instability.

The eddy current problem for non-axisymmetric currents in a finite-length cylinder may be tackled in a manner similar to Section IIB. Here, instead of using ring currents as the eddy current basis functions, one can utilize truncated stream function harmonic modes similar to Eq. (20), where the wavevector is limited to integer multiples of $\pi/l$. Mutual inductance and resistance matrices can then be computed based on the magnetic energy and heat dissipation [27]. Such matrices can be used to formulate a time-domain differential equation similar to Eq. (8) for eigenmode analysis. The resulting, non-axisymmetric finite-length eddy current time constants can be compared with Eq. (29) with $m \geq 1$.

The fact that Eq. (20) diagonalizes (is an eigenfunction for) both the surface Laplacian and magnetostatic normal field operators greatly simplified the time constant calculation (Eq. (27)). The analysis can easily extend to constructing a full time-domain solution for the self decay of arbitrary surface eddy currents. Here, the initial eddy current which developed, for example, as an image current for a step-function application of a specific driving field (such as that of an MRI gradient coil), can be decomposed into a sum of eigenfunctions Eq. (20). The time evolution of each component follows exponential decay with mode-dependent time constants given by Eq. (29). The dynamic magnetic field perturbation caused by the decaying eddy current can then be calculated through a transfer function between the stream function basis Eq. (20) and the spherical harmonic coefficients of the magnetic fields in an imaging field of view [28].

Our work has several limitations beyond idealized geometry. First, as mentioned above, we have ignored the current diffusion in the finite thickness of the cylinder wall, and only considered in-plane evolution of the eddy current. In practical situations this means that the time constants at high $|k|$ are less reliable if the skin depth at the corresponding frequency ($1/\tau$) is smaller than the wall thickness. Therefore our theory is most useful to estimate the time scale of the tail of the eddy current decay, which proceeds after the current diffusion within the wall thickness settles down. Second, we only considered an isolated cylinder and have ignored interactions through mutual inductance among different conductive cylinders in a nested structure. Numerical analysis of eddy current in such configuration has been explored in ref. [14]. Lastly, our experimental and simulation validation was far from comprehensive. In particular, the theoretical finding of non-monotonic decay of $\tau$ as a function of $|kr|$ for $m = 1$ has not been, to our knowledge, reported before, and warrants further experimental validation.

## V. Conclusion

We have derived a closed-form, analytical equation for the eddy current time constants of an infinitely long and thin-walled conductive cylinder. Unlike numerical solutions that address specific cases, the results provide a general, quantitative and easily accessible formula that relates time constants with the cylinder geometry, conductivity, and mode shapes. While based on idealized geometry, our results may be useful in guiding engineering designs, test interpretations, and simulation verifications in eddy current research.

## Acknowledgment

S.-K. L. acknowledges Dr. Matt Bernstein for discussions on dimensional analysis applied to MR engineering problems. The authors are employed by GE HealthCare and received salary and research support.